\documentclass[letterpaper, 10 pt, conference]{ieeeconf}  % Comment this line out if you need a4paper
\usepackage{graphicx}
\usepackage{dsfont}
\usepackage{amsmath}
\usepackage{amssymb}
\usepackage{float}

\newtheorem{example}{Example}

\newtheorem{thm}{Theorem}[section]

\newtheorem{assum}{Assumption}

\newtheorem{definition}{Definition}[section]
\newtheorem{lemma}{Lemma}[section]

\newtheorem{rem}{Remark}[section]

\usepackage{xcolor}
\usepackage{comment}

\usepackage{subfig} % IEEE recommended package for subfigures
\usepackage{caption} % For better caption control

\usepackage{lipsum} % For dummy text

\usepackage{mathtools}
\usepackage[ruled,vlined]{algorithm2e}

\usepackage[ruled]{algorithm2e}

\IEEEoverridecommandlockouts                              % This command is only needed if 
\title{
Transcending Classical LQR Design with Frequency-Aware Cost Functionals Under Model-Free Control Using Reinforcement Learning
}

\author{
Rene Ebunle Akupan $^{1}$,  
and Se Young Yoon $^{2}$ % <-this % stops a space
\thanks{$^{1}$ Rene Ebunle Akupan,
               Department of Electrical and Computer Engineering, 
               University of New Hampshire, Durham, NH 03824, USA.
        {\tt\small ear1080@usnh.edu}}%
\thanks{$^{2}$ Se Young Yoon, Department of Electrical and Computer Engineering, 
               University of New Hampshire, Durham, NH 03824, USA.
        {\tt\small seyoung.yoon@unh.edu}}        
}

\begin{document}

\maketitle
\thispagestyle{empty}
\pagestyle{empty}

\begin{abstract}
The classical Linear Quadratic Regulator (LQR) cannot directly impose frequency-domain objectives such as disturbance rejection, resonant peak suppression, or high-frequency roll-off. Existing model-free reinforcement learning (RL) formulations of LQR inherit this limitation. A frequency-domain LQR framework is proposed in which spectrally tuned cost functionals are embedded in a model-free RL architecture by augmenting the plant with frequency-dependent weighting dynamics, reducing the problem to a standard quadratic form on an augmented state. Two algorithms are developed, a policy iteration variant and a value iteration variant, and both converge to the algebraic Riccati equation solution and remain robust to exploration-induced bias. Simulation case studies confirm convergence to the model-based optimum and reveal hidden instability risks that constant-weight baselines fail to detect.\\

\end{abstract}

%%%%%%%%%%%%%%%%%%%%%%%%%%%%%%%%%%%%%%%%%%%%%%%%%%%%%%%%%%%%%%%%%%%%%%%%%%%%%%%%
\section{Introduction}

The foundation of modern automatic control was established more than two centuries ago, when James Watt developed a feedback mechanism to regulate the speed of the steam engine and inaugurated the era of industrial automation. Today, control systems are indispensable across power electronics, chemical processing, automotive manufacturing, aerospace, and steel production. Although design methodologies have evolved considerably, the central objective has remained unchanged, namely to optimize system performance and ensure stability, accurate dynamic response, steady-state precision, and robustness, while balancing implementation cost and design simplicity \cite{dorf2011modern}.

Classical control design has traditionally followed two complementary approaches. Frequency-domain methods synthesize compensators from the transfer function of the system to shape the closed-loop spectral response, drawing on an extensive body of theory and engineering practice \cite{VincentBompart2008, Iqbal2020}. These methods have proven especially effective in applications such as aircraft system identification and flight control, in which stability margins and spectral characteristics are central \cite{Hess2007, Morelli2020}. Their principal limitation is that they do not extend naturally to multiple-input multiple-output (MIMO) systems, in which cross-coupling between channels renders loop-by-loop design cumbersome. State-space methods, by contrast, operate directly in the time domain and accommodate MIMO systems through vector-matrix algebra. The most influential representative of this class is the Linear Quadratic Regulator (LQR), in which the designer specifies a quadratic cost functional and the optimal feedback law follows from the solution of an algebraic Riccati equation \cite{fazel2018global}.

Despite its central role in optimal control, classical LQR design is fundamentally constrained by its reliance on time-domain cost metrics. It cannot directly impose frequency-dependent objectives such as targeted disturbance rejection bandwidth, resonant peak suppression, or high-frequency roll-off, all of which are critical in applications such as power electronics, vibration isolation, and aerospace control \cite{Li2022ARevisi}. As a consequence, conventional LQR controllers may exhibit inadequate gain and phase margins under model uncertainty or measurement noise. Recent studies have shown that such controllers can produce poor high-frequency roll-off and amplified noise sensitivity \cite{Dörfler2023Certainty_Equivalence}. The foundational contributions of Gupta \cite{Gupta1980, Gupta1981, Gupta1982} addressed precisely this gap by introducing frequency-shaped cost functionals, in which the state and control penalty matrices are allowed to depend on frequency. By augmenting the plant with appropriate weighting dynamics, this approach attenuates high-frequency oscillations and enhances disturbance rejection within targeted spectral bands. Nevertheless, the framework of Gupta and the model-based extensions that followed \cite{Cai2024, Ezzine2010, HAMZAOUI2020, Owayjan2015} assume full knowledge of the system dynamics, which restricts their applicability in settings in which the model is unknown or time-varying.

In parallel with these developments, model-free reinforcement learning (RL) has emerged as a powerful data-driven alternative for optimal control synthesis when the system model is unavailable. Q-learning, policy gradient methods, integral reinforcement learning, and actor-critic schemes have been applied to the LQR problem with convergence guarantees \cite{Bhandari2024GlobalOptimalityGuarantees, Bian2016, Bradtke1994AdaptiveLQR,  fazel2018global, Jiang2012, LeeJaeYoung2022Integral_Qlearning, Rene2023, Zaheer2023DerivativeFeedback}. These methods learn control policies directly from input and state/output measurements, eliminating the system identification step. Recent advances have further extended their robustness to process and measurement noise, broadening their practical applicability \cite{Yaghmaie2023LQRControl, Zaheer2023DifferenceFeedback}. Existing model-free RL formulations of the LQR problem, however, operate exclusively in the time domain. They inherit the same spectral limitation as the classical LQR they are designed to learn. Consequently,  frequency-shaping objectives such as bandwidth control, resonance suppression, and noise attenuation lie outside the class of objectives that they can directly obtain.

A clear gap therefore remains in the literature. Frequency-aware control design is traditionally model-based, whereas model-free reinforcement learning methods typically lack mechanisms to enforce spectral objectives. Existing approaches do not provide a systematic framework for integrating frequency-shaped cost functionals into a fully model-free setting in a way that enables spectral objectives to be enforced directly from data. The present paper addresses this gap.

A frequency-domain LQR (FDLQR) framework is proposed that embeds spectrally tuned cost functionals within a model-free RL architecture. By augmenting the plant with frequency-dependent weighting dynamics and reformulating the resulting cost in the time domain, the framework reduces the frequency-shaped optimal control problem to a standard LQR problem on an augmented state, which can then be learned without prior knowledge of the system dynamics. The contributions of this work are as follows.
\begin{enumerate}
\item An augmented-state formulation of the frequency-shaped LQR problem is derived, which converts spectral cost objectives into an equivalent time-domain quadratic cost suitable for data-driven learning.
\item Model-free policy iteration and value iteration algorithms are introduced to learn the optimal FDLQR feedback gain from measurements, with and without an initial stabilizing policy respectively.
\item Convergence of both algorithms to the optimal solution is established, and the framework is validated on two case studies demonstrating spectral shaping and improved stability margins relative to constant-weight baselines.
\end{enumerate}

The remainder of the paper is organized as follows. Section~\ref{sec:theory} formalizes the problem. Section~\ref{sec:review_methods} reviews iterative LQR methods and the role of weighting-matrix selection. Section~\ref{sec:FACFnal} develops the frequency-aware cost functional, presents the proposed model-free policy iteration and value iteration algorithms, and establishes their theoretical guarantees. Section~\ref{sec:simulation} reports the numerical experiments, and Section~\ref{sec:conclusions} concludes.\label{introduction}

\section{Problem Formulation} \label{sec:theory}

A broad class of feedback control systems is characterized by linear time-invariant (LTI) dynamics in state-space form,
\begin{align}
\dot{x}(t) &= A x(t) + B u(t), & x(0) = x_0, & \quad t \in [0,T], \label{eq:state}
\end{align}
where $x(t) \in \mathbb{R}^n$ is the state vector, $u(t) \in \mathbb{R}^m$ is the control input, $A \in \mathbb{R}^{n \times n}$ is the state matrix, and $B \in \mathbb{R}^{n \times m}$ is the input matrix.

\begin{assum}[System model]\label{ass:linear_deterministic}
The system model is linear, deterministic, and noise-free.
\end{assum}

The control input is implemented through the static state feedback law
\begin{equation}
u(t) = -K x(t), \label{eq:feedback}
\end{equation}
where $K \in \mathbb{R}^{m \times n}$ is a constant gain matrix. Substituting \eqref{eq:feedback} into \eqref{eq:state} yields the closed-loop dynamics
\begin{equation}
    \dot{x}(t) = (A - BK)x(t),
    \label{eq:state_eq}
\end{equation}
and stabilization is achieved through an appropriate choice of $K$.

Several methods exist for computing $K$. Pole placement positions the closed-loop poles at prescribed locations to meet stability and performance specifications \cite{datta2003numerical, zhou1996robust}. Linear quadratic optimal control determines $K$ from the steady-state solution of the Riccati equation under a quadratic cost criterion \cite{anderson1989optimal}. Iterative heuristic selection adjusts $K$ empirically until acceptable closed-loop behavior is obtained. The eigenvalues of $(A - BK)$ in \eqref{eq:state_eq} determine the closed-loop poles.

The control input $u(t)$ is designed to minimize the quadratic performance index \cite{anderson1989optimal}
\begin{equation}
    J = \int_{0}^{T} \left( x^T(t) Q x(t) + u^T(t) R u(t) \right) dt 
        + x^T(T) S_T x(T),
    \label{eq:performance_index_finite}
\end{equation}
where $Q \succeq 0$ is the state penalty matrix, $R \succ 0$ is the control 
penalty matrix, and $S_T = S(T)$ is the terminal cost matrix. The solution 
yields the optimal control law
\begin{equation}
    u^*(t) = -K x(t),
    \label{eq:optimal_control}
\end{equation}
with gain $K = R^{-1}B^T P$, where $P(t)$ satisfies the differential Riccati 
equation \cite{anderson1989optimal}
\begin{equation}
    \dot{P} = A^T P + P A + Q - P B R^{-1} B^T P, \quad P(T) = S_T,
    \label{eq:diff_riccati}
\end{equation}
so that
\begin{equation}
    K = R^{-1} B^T P.
    \label{eq:feedback_gain}
\end{equation}
The optimal control law~\eqref{eq:optimal_control}--\eqref{eq:feedback_gain} 
therefore depends explicitly on the system matrices $(A, B)$, the design 
weights $(Q, R)$, and the terminal penalty $S_T$. In the data-driven setting 
considered here, $A$ and $B$ are unknown.

\begin{assum}[Stabilizability and Detectability]\label{ass:ctrl}
The pair $(A, B)$ is stabilizable, and the pair $\left(A, Q^{1/2}\right)$ is detectable, where $Q^{1/2}$ satisfies $Q = \left(Q^{1/2}\right)^T Q^{1/2}$.
\end{assum}

Under Assumption~\ref{ass:ctrl}, the solution of \eqref{eq:diff_riccati} converges to a steady-state value as $t \to \infty$, independent of $S_T$. Setting $\dot{P} = 0$ yields the Algebraic Riccati Equation (ARE)
\begin{equation}
 A^T P + P A + Q - P B R^{-1} B^T P = 0.
    \label{eq:riccati}
\end{equation}
The feedback gain $K$ is then constant, the optimal control law is time-invariant, and the terminal cost in \eqref{eq:performance_index_finite} is negligible for sufficiently large $T$. The performance index reduces to
\begin{equation}
    J_{ss} = \int_{0}^{\infty} \left( x^T(t) Q x(t) + u^T(t) R u(t) \right) dt.
    \label{eq:performance_index_infinite}
\end{equation}

Equations \eqref{eq:state} through \eqref{eq:performance_index_infinite} establish the foundation for the subsequent development.

\section{Iterative Approaches for LQR-Control and Weighting Matrices Selection}\label{sec:review_methods}

\subsection{Model-Based Optimal Control Approaches}

Solving the ARE \eqref{eq:riccati} directly is computationally challenging even when the system model is known. Iterative numerical methods address this difficulty. The Policy Iteration (PI) algorithm \cite{Kleinman1968}, summarized in Algorithm~\ref{alg:model_based_PI}, replaces the ARE with a sequence of Lyapunov equations \eqref{eq:Lyapunov}, which are computationally more tractable. Each iteration consists of two steps. The policy evaluation step where the cost matrix $P_j$ associated with the current policy $K_j$ is obtained from the Lyapunov equation, and the policy improvement step, where an updated policy $K_{j+1}$ is computed from \eqref{eq:policy_update}.

\begin{algorithm}[h]\caption{LQR Model-Based PI \cite{Kleinman1968}}\label{alg:model_based_PI}
\DontPrintSemicolon
\KwData{System matrices \( A \), \( B \); weighting matrices \( Q \), \( R \); initial \( K_0 \); \(j \leftarrow  0\).}
\KwResult{Optimal \( K \), \( P \).}
  \Repeat{$\| P_j - P_{j-1} \| < \varepsilon $}{
  \textbf{Policy Evaluation:}  
        Compute \( P_j \) corresponding to \( K_j \) through
        \begin{equation}
            A_j^T P_j + P_j A_j+ Q + K_j^T R K_j = 0, \label{eq:Lyapunov}
        \end{equation}
        where \( A_j = A - B K_j \). \\
     \textbf{Policy Improvement:}  
        Derive the improved policy \( K_{j+1} \) using
        \begin{equation}
            K_{j+1} = R^{-1} B^T P_j. \label{eq:policy_update}
        \end{equation}
        \(j \leftarrow j +1\)
}
for some tolerance $\varepsilon > 0$ and $j \geq 1$
\end{algorithm}

The iteration converges to the optimal pair $(P^*, K^*)$ provided that the initial policy $K_0$ is stabilizing \cite{Kleinman1968}, and stability is preserved at every iteration.

\begin{rem}
For open-loop stable systems, the initial stabilizing policy in Algorithm~\ref{alg:model_based_PI} can be set to $K_0 = 0$. For systems with unknown dynamics, however, identifying such a policy is non-trivial.
\end{rem}

Value Iteration (VI) algorithms address this limitation by updating the cost matrix $P$ recursively rather than solving a Lyapunov equation at each step \cite{Bian2016}.

\begin{definition}[Bounded Sequence]\label{defn:bounded_sequence}
Let $\{\mathcal{B}_q\}_{q=0}^\infty$, where $\mathcal{B}_q \subset \mathbb{R}^{n\times n}$, denote a sequence of bounded, non-empty sets of matrices satisfying
\begin{enumerate}
\renewcommand{\labelenumi}{\roman{enumi}.)}
    \item Monotonic containment, i.e., $\mathcal{B}_q \subseteq \mathcal{B}_{q+1}$
    \item Convergence to positive definite matrices, i.e., $\lim\limits_{q\to\infty} \mathcal{B}_q = \mathbb{S}_{+}^n$
\end{enumerate}
for all $q \in \mathbb{Z}_+$, where $\mathbb{S}_{+}^n$ is the set of positive semi-definite $n \times n$ matrices.
\end{definition}

The VI algorithm performs recursive updates on the difference Riccati equation using a step-size sequence $\{\epsilon_j\}$ that satisfies $\epsilon_j > 0$ for all $j \in \mathbb{N}$, $\lim_{j \to \infty} \epsilon_j = 0$, and $\sum_{j=0}^\infty \epsilon_j^2 < \infty$. This formulation removes the requirement of knowing the initial stabilizing gain. However, VI typically requires more iterations to converge, regardless of whether state or output feedback is used \cite{Lewis2012, Rizvi2020}.

\begin{algorithm}[h]\caption{LQR Model-Based VI \cite{Bian2016}}\label{alg:model_based_VI}
\DontPrintSemicolon
\KwData{System matrices \( A \), \( B \); weighting matrices \( Q \), \( R \); initial \( P_0  \succ 0\); \(j \leftarrow 0\); \(q\leftarrow 0\).}
\KwResult{Optimal \( P \).}
  \textbf{loop:}
   $\tilde{P}_{j+1} \leftarrow P_j + \epsilon_j (A^TP_j + P_jA - P_jBR^{-1}B^TP_j + Q)$\\
   \textbf{if} $ \quad \tilde{P}_{j+1} \notin \mathcal{B}_q \quad$    \textbf{then}
        $\quad P_{j+1} \leftarrow P_0,$  $ \quad q \leftarrow q + 1$
      \textbf{elsif} $\quad  \|\tilde{P}_{j+1} - P_j\|/\epsilon_j < \varepsilon$\\
           $\quad$ \textbf{return} $P_j$ as an approximation to $P^*$\\
        \textbf{else} $\quad P_{j+1} \leftarrow \tilde{P}_{j+1}$\\
        \textbf{endif}\\
    $j \leftarrow j + 1$\\
\textbf{endloop}\\
for some tolerance $\varepsilon > 0$ and $j \geq 1$
\end{algorithm}

\begin{rem}
Algorithms~\ref{alg:model_based_PI} and~\ref{alg:model_based_VI} are model-dependent, since both require knowledge of $(A, B)$ to compute the feedback gain.
\end{rem}

\subsection{Model-Free Optimal Control Approaches}

Several Adaptive Dynamic Programming (ADP) approaches relax the model-knowledge requirement, with some relying on partial model information \cite{Vrabie2009, Lemei2015} and others operating without any model knowledge \cite{Bian2016, Jiang2012, Subbarao2016}. Among the latter, an early model-free state-feedback PI algorithm was introduced in \cite{Jiang2012} and is reproduced in Algorithm~\ref{alg:model_free_PI}.

\begin{algorithm}[h]\caption{State Feedback LQR Model-Free PI \cite{Jiang2012}}\label{alg:model_free_PI}
\DontPrintSemicolon
\KwData{Choose the weighting matrices \( Q \), \( R \).}
\textbf{Initialization:} Begin initialization by selecting the initial stabilizing control policy \( u_0 = -K_0 x + \eta \), where \( \eta \) denotes the probing noise signal to facilitate system excitation. Set  \( j \leftarrow 0 \).\\
\textbf{Data Acquisition:} Apply \( u_0 \) and collect the real-time data over the time interval \( t \in [t_0, t_\ell] \), where \( t_\ell = t_0 + \ell T_s \) and \( T_s \) represents a fixed sampling period. \\
  \Repeat{$\| P_j - P_{j-1} \| < \varepsilon$}{
  \textbf{Policy Evaluation and Improvement:} Solve the Bellman equation for the unknown matrices $P_j$ and $K_{j+1}$
      \begin{align} \label{eq:model_free_PI}
        & x^T(t+T_s)P_j x(t+T_s) - x^T(t)P_j x(t) \nonumber\\
        &= -\int_{t}^{t+T_s} x^T(\tau)(Q + K_j^T RK_j)x(\tau)d\tau \nonumber \\
        & \quad + 2 \int_{t}^{t+T_s} (u(\tau) + K_j x(\tau))^T RK_{j+1} x(\tau) d\tau. 
    \end{align}
        \(j \leftarrow j +1\)
}
for some tolerance $\varepsilon > 0$ and $j \geq 1$
\end{algorithm}

Algorithm~\ref{alg:model_free_PI} eliminates the model dependence of Algorithm~\ref{alg:model_based_PI} but retains the requirement of an initial stabilizing gain, which is restrictive for unstable systems with unknown dynamics. The model-free VI approach in \cite{Bian2016}, given in Algorithm~\ref{alg:model_free_VI}, removes this requirement by using the recursive learning equation \eqref{eq:model_free_VI} to compute
\begin{equation*}
H_j = A^T P_j + P_j A \quad \text{and} \quad K_j = R^{-1} B^T P_j.
\end{equation*}

\begin{algorithm}[h]\caption{State Feedback LQR Model-Free VI \cite{Bian2016} }\label{alg:model_free_VI}
\DontPrintSemicolon
\KwData{Choose the weighting matrices \( Q \), \( R \).}
\textbf{Initialization:} Begin by selecting initial \( P_0  \succ 0\); \(j \leftarrow 0\); \(q\leftarrow 0\).\\
\textbf{Data Acquisition:} Apply \( u_0 \) and collect the real-time data over the time interval \( t \in [t_0, t_\ell] \), where \( t_\ell = t_0 + \ell T_s \) and \( T_s \) represents a fixed sampling period. \\
  \textbf{loop:}
  Solve the Bellman equation for the unknown matrices $H_j$ and $K_j$:
   \begin{align} \label{eq:model_free_VI}
        & x^T(t+T_s)P_j x(t+T_s) - x^T(t)P_j x(t) \nonumber\\
        &= \int_{t}^{t+T_s} x^T(\tau) H_j x(\tau)d\tau \nonumber \\
        &\quad + 2 \int_{t}^{t+T_s} u^T(\tau)R K_j x(\tau) d\tau. 
    \end{align}
  Update $\tilde{P}_{j+1}$ as
   $\tilde{P}_{j+1} \leftarrow P_j + \epsilon_j (H_j+ Q - K^T_jRK_j )$\\
   \textbf{if} $ \quad \tilde P_{j+1} \notin \mathcal{B}_q \quad$    \textbf{then}
        $\quad P_{j+1} \leftarrow P_0,$  $ \quad q \leftarrow q + 1$
      \textbf{elsif} $\quad  \|\tilde{P}_{j+1} - P_j\|/\epsilon_j < \varepsilon$\\
           $\quad$ \textbf{return} $P_j$ as an approximation to $P^*$\\
        \textbf{else} $\quad P_{j+1} \leftarrow \tilde{P}_{j+1}$\\
        \textbf{endif}\\
    $j \leftarrow j + 1$\\
\textbf{endloop}\\
for some tolerance $\varepsilon > 0$ and $j \geq 1$
\end{algorithm}

\begin{rem}
Algorithms~\ref{alg:model_based_PI} through~\ref{alg:model_free_VI} assume that the cost matrices $Q$ and $R$ are constant. Although these matrices govern closed-loop performance, selecting their values to satisfy frequency-domain requirements such as a prescribed bandwidth is non-trivial. This limitation is the principal motivation for the frequency-aware formulation developed in Section~\ref{sec:FACFnal}.
\end{rem}

\subsection{Selection of Weighting Matrices}

No universally prescribed methodology exists for selecting the penalty matrices $Q$ and $R$ that gives a prescribed closed shaping. A common starting point is to define them as diagonal matrices, with each diagonal entry chosen according to the maximum permissible deviation of the corresponding state or input variable. Subsequent tuning is iterative and largely heuristic, balancing state regulation against control effort. Algorithm~\ref{alg:lqr_tuning} summarizes this process in a model-based setting, without loss of generality.

\begin{algorithm}[h]\caption{Iterative LQR Tuning}\label{alg:lqr_tuning}
\DontPrintSemicolon
\KwData{System matrices \( A \), \( B \); initial \( Q \), \( R \).}
\KwResult{Optimal feedback gain \( K \), closed-loop response.}
\textbf{Procedure} LQR\_Tuning($A, B, Q, R$)\;
  \While{performance not satisfactory}{
  Compute Riccati feedback gain: \( K = R^{-1}B^T P\) where \( P \) solves the Algebraic Riccati Equation (ARE): \(A^T P + P A - P B R^{-1} B^T P + Q = 0\).\;
  Form the closed-loop state matrix: \(A_{\text{cl}} = A - B K\).\;
  Evaluate system response:  
        \begin{itemize}
            \item Frequency-domain (bandwidth, stability margins),
            \item Time-domain (step response, settling time).\end{itemize}
 Adjust \( Q \) and \( R \) weights based on performance analysis.\;
}
\textbf{return} \( K \), \( A_{\text{cl}} \)
\end{algorithm}

Larger entries in $Q$ impose stronger penalties on deviations of the corresponding state, while larger entries in $R$ penalize control effort more heavily. Achieving a $Q$ and $R$ pair that simultaneously satisfies time-domain and frequency-domain performance objectives is therefore a non-trivial design problem.

\section{Frequency-Aware Cost Functional} \label{sec:FACFnal}

The work of Gupta \cite{Gupta1980} extended optimal control theory to cost functionals incorporating frequency-dependent state and control penalty matrices, denoted as $Q(j\omega)$ and $R(j\omega)$ respectively. These penalty terms can be designed to vary across frequency ranges, and certain controllers derived from this formulation exhibit phase-lag compensator behavior, which is effective in attenuating high-frequency dynamics. Frequency-dependent matrices cannot, however, be combined directly with time-domain variables in the conventional performance index \eqref{eq:performance_index_infinite}. The cost must therefore be first expressed in the frequency domain as
\begin{equation}\label{eq:performance_index_infinite_FD}
J = \int_{-\infty}^{\infty} \left[ x^*(j\omega) Q(j\omega) x(j\omega) + u^*(j\omega) R(j\omega) u(j\omega) \right] d\omega,
\end{equation}
where $^*$ denotes the Hermitian operation (conjugate transpose), and $Q(j\omega) \succeq 0$ and $R(j\omega) \succ 0$ are constrained accordingly. The remaining task is to shape these cost matrices as functions of frequency.

\begin{thm}[Parseval's Theorem]\label{thm_parseval}
Let $f(t) : \mathbb{R} \to \mathbb{R}^n$ be a square-integrable function, $\int_{-\infty}^{\infty} f^T(t)f(t)\,dt < \infty$, and let $F(j\omega)$ denote its symmetric Fourier transform, defined by $F(j\omega) = \mathcal{F}\{f(t)\} = \frac{1}{\sqrt{2\pi}}\int_{-\infty}^{\infty}f(t)e^{-j\omega t}\,dt$, with the corresponding inverse Fourier transform $f(t) = \mathcal{F}^{-1}\{F(j\omega)\} = \frac{1}{\sqrt{2\pi}}\int_{-\infty}^{\infty}F(j\omega)e^{+j\omega t}\,d\omega$. Then
\[
\int_{-\infty}^{\infty}f^T(t)f(t)\,dt = \int_{-\infty}^{\infty}F^*(j\omega)F(j\omega)\,d\omega,
\]
where $F^*(j\omega) = \overline{F(j\omega)}^T$.
\end{thm}

\begin{proof}
Substituting the inverse Fourier transform into the time-domain energy integral,
\begin{align*}
\int_{-\infty}^{\infty} f^T(t)f(t) \, dt &= \int_{-\infty}^{\infty} f^T(t) \left( \frac{1}{\sqrt{2\pi}} \int_{-\infty}^{\infty} F(j\omega) e^{j\omega t} \, d\omega \right) dt \\
&= \frac{1}{\sqrt{2\pi}} \int_{-\infty}^{\infty} \left( \int_{-\infty}^{\infty} f^T(t) e^{j\omega t} \, dt \right) F(j\omega) \, d\omega,
\end{align*}
by Fubini's theorem. The inner integral is the Fourier transform of $f(t)$ at $-\omega$, transposed, so
\begin{align*}
\int_{-\infty}^{\infty} f^T(t)f(t) \, dt &= \frac{1}{\sqrt{2\pi}} \int_{-\infty}^{\infty} \left( \sqrt{2\pi} F(j\omega) \right)^T F(j\omega) \, d\omega \\
&= \int_{-\infty}^{\infty} F^*(-j\omega) F(j\omega) \, d\omega.
\end{align*}
Replacing $-\omega$ with $\omega$ over the symmetric integration domain completes the proof.
\end{proof}

\begin{definition}[State and Input Filter] \label{defn:state_input_filter}
Let $x(j\omega) \in \mathbb{C}^n$ and $u(j\omega) \in \mathbb{C}^m$ denote the Fourier transforms of the state $x(t) \in \mathbb{R}^n$ and input $u(t) \in \mathbb{R}^m$ of the system in \eqref{eq:state}, with $x(t) = u(t) = 0$ for $t < 0$.
\begin{enumerate}
    \item A state filter is a frequency-dependent matrix $Q_f(j\omega) \in \mathbb{C}^{q \times n}$ that maps $x(j\omega)$ to the filtered state $X_f(j\omega)$ via
    \begin{equation}
        X_f(j\omega) = Q_f(j\omega) x(j\omega).
        \label{eq:state_filter}
    \end{equation}
    The filter $Q_f$ is causal and stable with $\sup_{\omega \in \mathbb{R}} \|Q_f(j\omega)\| < \infty$.
    \item An input filter is a frequency-dependent matrix $R_f(j\omega) \in \mathbb{C}^{m \times m}$ that maps $u(j\omega)$ to the filtered input $U_f(j\omega)$ via
    \begin{equation}
        U_f(j\omega) = R_f(j\omega) u(j\omega).
        \label{eq:input_filter}
    \end{equation}
    The filter $R_f$ is causal (but not strictly causal) and stable with $\sup_{\omega \in \mathbb{R}} \|R_f(j\omega)\| < \infty$.
\end{enumerate}
\end{definition}

This frequency-domain cost \eqref{eq:performance_index_infinite_FD} is converted to an equivalent time-domain cost through spectral factorization of $x^*(j\omega)Q(j\omega)x(j\omega)$ and $u^*(j\omega)R(j\omega)u(j\omega)$ into $X_f^*(j\omega)X_f(j\omega)$ and $U_f^*(j\omega)U_f(j\omega)$, in accordance with \eqref{eq:state_filter} and \eqref{eq:input_filter}. The factorization satisfies
\begin{equation}\label{eq:matrix_Qf}
Q_f^*(j\omega)Q_f(j\omega) = Q(j\omega) \succeq 0 \quad \forall \omega,
\end{equation}
\begin{equation}\label{eq:matrix_Rf}
R_f^*(j\omega)R_f(j\omega) = R(j\omega) \succ 0 \quad \forall \omega,
\end{equation}
Substituting \eqref{eq:matrix_Qf} and \eqref{eq:matrix_Rf} into \eqref{eq:performance_index_infinite_FD} and applying the filter definitions yields
\begin{equation}
J = \int_{-\infty}^{\infty} \left[ X_f^*(j\omega)X_f(j\omega) + U_f^*(j\omega)U_f(j\omega) \right] d\omega.
\label{eq:cost_FD}
\end{equation}
Theorem~\ref{thm_parseval} converts \eqref{eq:cost_FD} into the equivalent time-domain expression as
\begin{equation}
J = \int_{0}^{\infty} \left[ x_f^T(t)x_f(t) + u_f^T(t)u_f(t) \right] dt.
\label{eq:cost_FDTD}
\end{equation}
The frequency-dependent weightings $Q(j\omega)$ and $R(j\omega)$ are absorbed into the dynamics through $Q_f(j\omega)$ and $R_f(j\omega)$, which admit state-space realizations. The state filter is realized as
\begin{equation}
\dot{z}_x(t) = A_x z_x(t) + B_x x(t),
\label{eq:state_state}
\end{equation}
\begin{equation}
x_f(t) = C_x z_x(t) + D_x x(t),
\label{eq:state_output}
\end{equation}
so that $Q_f(s) = C_x(sI-A_x)^{-1}B_x + D_x$ is causal. The feedforward matrix $D_x$ vanishes when $Q_f(j\omega)$ is strictly proper. The input filter is realized as
\begin{equation}
\dot{z}_u(t) = A_u z_u(t) + B_u u(t),
\label{eq:input_state}
\end{equation}
\begin{equation}
u_f(t) = C_u z_u(t) + D_u u(t),
\label{eq:input_output}
\end{equation}
so that $R_f(s) = C_u(sI-A_u)^{-1}B_u + D_u$ is causal. The dimensions of the filter matrices are $A_x \in \mathbb{R}^{n_f\times n_f}$, $B_x \in \mathbb{R}^{n_f\times n}$, $C_x \in \mathbb{R}^{n\times n_f}$, $D_x \in \mathbb{R}^{n\times n}$, $A_u \in \mathbb{R}^{m_f\times m_f}$, $B_u \in \mathbb{R}^{m_f\times m}$, $C_u \in \mathbb{R}^{m\times m_f}$, and $D_u \in \mathbb{R}^{m\times m}$.

The complete system dynamics are then given by
\begin{equation}
\frac{d}{dt} \underbrace{
\begin{bmatrix}
x(t) \\ 
z_x(t) \\ 
z_u(t)
\end{bmatrix}
}_{\dot{\bar{x}}(t)}
=
\underbrace{ \begin{bmatrix} 
A & 0 & 0 \\
B_x & A_x & 0 \\
0 & 0 & A_u
\end{bmatrix}}_{\bar{A}}
\underbrace{ \begin{bmatrix}
x(t) \\
z_x(t) \\
z_u(t)
\end{bmatrix}}_{\bar{x}(t)}
+
\underbrace{ \begin{bmatrix}
B \\
0 \\
B_u
\end{bmatrix}}_{\bar{B}}
u(t),
\label{eq:state_space_aug}
\end{equation}
or in compact form,
\begin{equation}
\dot{\bar{x}}(t) = \bar{A}\,\bar{x}(t) + \bar{B}u(t).
\label{eq:state_aug}
\end{equation}

\begin{lemma}[Augmented FDLQR Cost Form]\label{lem:augmented_fdlqr}
Consider the augmented system \eqref{eq:state_aug} with state filter realization \eqref{eq:state_state}--\eqref{eq:state_output} and input filter realization \eqref{eq:input_state}--\eqref{eq:input_output}. The frequency-domain cost \eqref{eq:performance_index_infinite_FD}, equivalently expressed via \eqref{eq:cost_FDTD}, reduces to the quadratic form
\begin{equation}\label{eq:final_cost}
    J = \int_0^\infty \left[ \bar{x}^T(t) \bar{Q} \bar{x}(t) + u^T(t) \bar{R} u(t) + 2\bar{x}^T(t) \bar{N} u(t) \right] dt,
\end{equation}
where the augmented weighting matrices are
\begin{equation} \label{eq:augmented_matrices}
\left.
\def\arraystretch{1.2}
\begin{aligned}
    \bar{Q} &\mathrel{\mathop:}= \begin{bmatrix}
        D_x^T D_x & D_x^T C_x & 0 \\
        C_x^T D_x & C_x^T C_x & 0 \\
        0 & 0 & C_u^T C_u
    \end{bmatrix}, \quad
    \bar{N} \mathrel{\mathop:}= \begin{bmatrix}
        0 \\ 0 \\ C_u^T D_u
    \end{bmatrix},\\
    \bar{R} & \mathrel{\mathop:}= D_u^T D_u \succ 0.
\end{aligned}
\right\rbrace
\end{equation}
\end{lemma}

\begin{proof}
Substituting \eqref{eq:state_output} and \eqref{eq:input_output} into \eqref{eq:cost_FDTD} gives
\begin{align}\label{eq:augmented_state_cost}
J &= \int_0^\infty \Big[
(C_x z_x(t) + D_x x(t))^T (C_x z_x(t) + D_x x(t)) \nonumber  \\
 &\quad + (C_u z_u(t) + D_u u(t))^T (C_u z_u(t) + D_u u(t)) \Big] dt  \nonumber  \\
&= \int_0^\infty \Big[ x^T(t) D_x^T D_x x(t) + 2x^T(t) D_x^T C_x z_x(t) \nonumber \\
&\quad + z_x^T(t) C_x^T C_x z_x(t) + z_u^T(t) C_u^T C_u z_u(t)  \nonumber \\
&\quad + 2z_u^T(t) C_u^T D_u u(t) + u^T(t) D_u^T D_u u(t) \Big] dt.
\end{align}
Collecting terms with respect to the augmented state $\bar{x}(t) = [x^T(t), z_x^T(t), z_u^T(t)]^T$ and identifying the coefficients yields \eqref{eq:final_cost} with $\bar{Q}$, $\bar{N}$, and $\bar{R}$ as in \eqref{eq:augmented_matrices}.
\end{proof}

The cost form in \eqref{eq:final_cost}, together with the auxiliary matrices
\begin{equation*}
\widetilde{A} \triangleq \bar{A} - \bar{B}\bar{R}^{-1}\bar{N}^T, \qquad \widetilde{Q} \triangleq \bar{Q} - \bar{N}\bar{R}^{-1}\bar{N}^T,
\end{equation*}
provides the basis for the optimality and stability analysis under the following assumption.

\begin{assum}\label{ass:stability_optimality}
The augmented system \eqref{eq:state_aug}, together with the matrices defined in Lemma~\ref{lem:augmented_fdlqr}, satisfies the following.
\begin{enumerate}
\renewcommand{\labelenumi}{\roman{enumi}.)}
    \item The pair $(\bar{A}, \bar{B})$ is stabilizable.
    \item The state and input filters $Q_f(j\omega)$ and $R_f(j\omega)$ are rational and proper, with minimal state-space realizations $(A_x, B_x, C_x, D_x)$ and $(A_u, B_u, C_u, D_u)$.
    \item $\bar{R} = D_u^T D_u \succ 0$.
    \item $\widetilde{Q} \succeq 0$.
    \item The pair $(\widetilde{A}, \widetilde{Q}^{1/2})$ is detectable, where $\widetilde{Q} = (\widetilde{Q}^{1/2})^T \widetilde{Q}^{1/2}$.
\end{enumerate}
\end{assum}

\begin{thm}[Augmented FDLQR Optimality and Stability]\label{thm_FDLQR}
Under Assumption~\ref{ass:stability_optimality}, the cost \eqref{eq:final_cost} subject to the dynamics \eqref{eq:state_aug} admits a unique optimal control law
\begin{equation}
    u^*(t) = -\bar{K} \bar{x}(t),
    \label{eq:feedback_law}
\end{equation}
with feedback gain
\begin{equation}
    \bar{K} = \bar{R}^{-1} (\bar{B}^T \bar{P} + \bar{N}^T),
    \label{eq:feedback_gain_aug}
\end{equation}
where $\bar{P} = \bar{P}^T \succeq 0$ is the unique positive semi-definite solution to the algebraic Riccati equation
\begin{equation} \label{eq:aug_riccati}
\bar{P}\widetilde{A} + \widetilde{A}^T \bar{P} - \bar{P}\bar{B}\bar{R}^{-1}\bar{B}^T \bar{P} + \widetilde{Q} = 0.
\end{equation}
The closed-loop system $\dot{\bar{x}}(t) = (\bar{A} - \bar{B}\bar{K})\bar{x}(t)$ is asymptotically stable, and the minimum value of of the cost $J$ is $\bar{x}_0^T \bar{P} \bar{x}_0$, where $\bar{x}_0 = \bar{x}(0)$.
\end{thm}

\begin{proof}
The Hamiltonian for the cost \eqref{eq:final_cost} subject to \eqref{eq:state_aug} is
\begin{align}
\mathcal{H}(\bar{x}(t), u(t), \lambda (t)) &= \bar{x}^T(t) \bar{Q} \bar{x}(t) + u^T(t) \bar{R} u(t) \nonumber \\
& + 2\bar{x}^T(t) \bar{N} u(t) + \lambda^T (\bar{A} \bar{x}(t) + \bar{B} u(t)),
\end{align}
where $\lambda(t) \in \mathbb{R}^{n_x}$ is the costate. Setting $\partial \mathcal{H}/\partial u = 0$ yields
\begin{equation} \label{eq:control_costate_relation}
u^*(t) = -\bar{R}^{-1}\left(\bar{N}^T\bar{x}(t) + \tfrac{1}{2}\bar{B}^T \lambda(t)\right),
\end{equation}
and the costate equation is
\begin{equation}\label{eq:costate}
\dot{\lambda}(t) = -\frac{\partial \mathcal{H}}{\partial \bar{x}} = -2\bar{Q}\bar{x}(t) - 2\bar{N}u(t) - \bar{A}^T \lambda (t).
\end{equation}
For infinite-horizon problems, the linear costate-state relation
\begin{equation}
    \lambda(t) = 2 \bar{P} \bar{x}(t), \quad \text{for some } \bar{P} = \bar{P}^T,
    \label{eq:costate_relation}
\end{equation}
substituted into \eqref{eq:control_costate_relation}, yields the linear state feedback law
\begin{equation}
u^*(t) = -\bar{R}^{-1}(\bar{N}^T + \bar{B}^T \bar{P})\bar{x}(t) = -\bar{K} \bar{x}(t),
\label{eq:feedback_lawproof}
\end{equation}
which is \eqref{eq:feedback_law} with $\bar{K}$ as in \eqref{eq:feedback_gain_aug}. Substituting \eqref{eq:costate_relation} and \eqref{eq:feedback_lawproof} into the Hamiltonia which vanishes at $u^*(t)$ produces
\[\bar{P} \bar{A} + \bar{A}^T \bar{P} - (\bar{P}\bar{B} + \bar{N})\bar{R}^{-1}(\bar{B}^T \bar{P} + \bar{N}^T) + \bar{Q} = 0,\]
which simplifies, using $\widetilde{A} = \bar{A} - \bar{B}\bar{R}^{-1}\bar{N}^T$ and $\widetilde{Q} = \bar{Q} - \bar{N}\bar{R}^{-1}\bar{N}^T$, to the algebraic Riccati equation \eqref{eq:aug_riccati}. Under Assumption~\ref{ass:stability_optimality}, the existence of a unique positive semi-definite solution $\bar{P}$, the asymptotic stability of the closed-loop system, and the minimum cost identity $J^* = \bar{x}_0^T \bar{P} \bar{x}_0$ follow from standard results on linear quadratic regulation \cite{anderson1989optimal, datta2003numerical}.
\end{proof}

\begin{rem}
A sufficient condition for stabilizability in Assumption~\ref{ass:stability_optimality}(i) is that $(A, B)$ is stabilizable and the filter dynamics $A_x$, $A_u$ are Hurwitz. Strengthening detectability in Assumption~\ref{ass:stability_optimality}(v) to observability, or equivalently requiring $\widetilde{Q} \succ 0$, additionally guarantees that the Riccati solution is full rank, i.e. $\bar{P}  \succ 0$.
\end{rem}
\begin{rem}
 The Riccati equation \eqref{eq:aug_riccati} is solved numerically, and Theorem~\ref{thm_FDLQR} provides the model-based foundation for the data-driven algorithms developed in the remainder of this section.
\end{rem}

\subsection{Model-Free Learning Algorithms}

The model-based result of Theorem~\ref{thm_FDLQR} is now extended to the model-free setting. Building on the learning equation \eqref{eq:model_free_PI}, the augmented-state representation of the FDLQR learning equation for policy iteration is
\begin{equation}
\begin{aligned}\label{eq:model_free_PI_FDLQR}
& \bar{x}^T(t+T_s) \bar{P}_j \bar{x}(t+T_s) - \bar{x}^T(t) \bar{P}_j \bar{x}(t)  \\
& = -\int_t^{t+T_s} \bar{x}^T(\tau) (\bar{Q} + \bar{K}_j^T \bar{R} \bar{K}_j - 2\bar{N} \bar{K}_j) \bar{x}(\tau) \, d\tau \\
& + 2 \int_t^{t+T_s} \left( u(\tau) + \bar{K}_j \bar{x}(\tau) \right)^T (\bar{R} \bar{K}_{j+1} - \bar{N}^T) \bar{x}(\tau) \, d\tau.
\end{aligned}
\end{equation}
The unknowns $\bar{P}_j$ and $\bar{K}_{j+1}$ are estimated by least squares from $\ell$ data tuples $\mathcal{Z} = \{(x(t), z_x(t), z_u(t))\}$ collected over the intervals $[(i-1)T_s, iT_s]$, $i = 1, 2, \ldots, \ell$, following the approach of \cite{Jiang2012}. Algorithm~\ref{alg:model_free_PI_FDLQR} summarizes the resulting iterative procedure.

\begin{algorithm}[h]\caption{State Feedback FDLQR Model-Free PI}\label{alg:model_free_PI_FDLQR}
\DontPrintSemicolon
\KwData{Design the frequency domain weighting matrices \( \bar{Q} \), \( \bar{R} \) and \( \bar{N} \) according to closed loop frequency domain requirement.}
\textbf{Initialization:} Begin initialization by selecting the initial stabilizing control policy \( u_0 = -\bar{K}_0 \bar{x} + \eta \), where \( \eta \) denotes the probing noise signal to facilitate system excitation. Set  \( j \leftarrow 0 \).\\
\textbf{Data Acquisition:} Apply \( u_0 \) and collect the real-time data over the time interval \( t \in [t_0, t_\ell] \), where \( t_{\ell} = t_0 + \ell T_s \) and \( T_s \) represents a fixed sampling period. \\
  \Repeat{$\| P_j - P_{j-1} \| < \varepsilon$}{
  \textbf{Policy Evaluation and Improvement:} Solve the Bellman equation for the unknown matrices $\bar{P}_j$ and $\bar{K}_{j+1}$
    \begin{equation*}
        \begin{aligned}
        & \bar{x}^T(t+T_s) \bar{P}_j \bar{x}(t+T_s) -  \bar{x}^T(t) \bar{P}_j \bar{x}(t)  \\
        & = -\int_t^{t+T_s} \bar{x}^T(\tau) (\bar{Q}  + \bar{K}_j^T \bar{R} \bar{K}_j -2\bar{N} \bar{K}_j ) \bar{x}(\tau) \, d\tau \\
        & + 2 \int_t^{t+T_s} \left( u(\tau) + \bar{K}_j \bar{x}(\tau) \right)^T (\bar{R} \bar{K}_{j+1}-\bar{N}^T) \bar{x}(\tau) \, d\tau.
        \end{aligned}
    \end{equation*}
        \(j \leftarrow j +1\)
}
for some tolerance $\varepsilon > 0$ and $j \geq 1$
\end{algorithm}

The algorithm collects state, filtered state, and filtered input signals to construct the data matrices required for the least-squares solution. A stable initial policy $\bar{K}_0$ generates the dataset, which remains fixed across iterations. Since $\bar{P}_j$ contains $\frac{n_x(n_x+1)}{2}$ distinct elements and $\bar{K}_{j+1}$ has $m n_x$ elements, at least $\ell \geq \frac{n_x(n_x+1)}{2} + m n_x$ data points are required for a unique solution.

\begin{rem}
Persistent excitation is required during the learning phase. An exploration signal $\eta(t)$, typically a sum of sinusoids of distinct frequencies or band-limited white noise, is added to the input. Once the algorithm has converged, the exploration signal can be removed without affecting the stability or performance of the learned policy.
\end{rem}

When the system is unstable and an initial stabilizing policy is unavailable, Algorithm~\ref{alg:model_free_PI_FDLQR} cannot be applied. In this case, a value iteration scheme is used. Building on \eqref{eq:model_free_VI}, the FDLQR learning equation for value iteration is
\begin{align} \label{eq:model_free_VI_FDLQR}
        & \bar{x}^T(t+T_s) \bar{P}_j \bar{x}(t+T_s) - \bar{x}^T(t) \bar{P}_j \bar{x}(t) \nonumber\\
        &= \int_{t}^{t+T_s} \bar{x}^T(\tau) \bar{H}_j \bar{x}(\tau)d\tau \nonumber \\
        &\quad + 2 \int_{t}^{t+T_s} u^T(\tau) (\bar{R} \bar{K}_j - \bar{N}^T) \bar{x}(\tau) d\tau, 
    \end{align}
where $\bar{H}_j = \bar{A}^T \bar{P}_j + \bar{P}_j \bar{A}$ and $\bar{K}_j = \bar{R}^{-1} (\bar{B}^T \bar{P}_j + \bar{N}^T)$. Algorithm~\ref{alg:model_free_VI_FDLQR} summarizes the procedure, following the structure of \cite{Bian2016}.

\begin{algorithm}[h]\caption{State Feedback FDLQR Model-Free VI}\label{alg:model_free_VI_FDLQR}
\DontPrintSemicolon
\KwData{Design the frequency domain weighting matrices \( \bar{Q} \), \( \bar{R} \) and \( \bar{N} \) according to closed loop frequency domain requirement.}
\textbf{Initialization:} Begin by selecting initial \( \bar{P}_0  \succ 0\); \(j \leftarrow 0\); \(q\leftarrow 0\).\\
\textbf{Data Acquisition:} Apply \( u_0 \) and collect the real-time data over the time interval \( t \in [t_0, t_\ell] \), where \( t_\ell = t_0 + \ell T_s \) and \( T_s \) represents a fixed sampling period. \\
  \textbf{loop:}
  Solve the Bellman equation for the unknown matrices $\bar{H}_j$ and $\bar{K}_j$:
 \begin{align*}
        & \bar{x}^T(t+T_s) \bar{P}_j \bar{x}(t+T_s) - \bar{x}^T(t) \bar{P}_j \bar{x}(t) \nonumber\\
        &= \int_{t}^{t+T_s} \bar{x}^T(\tau) \bar{H}_j \bar{x}(\tau)d\tau \nonumber \\
        &\quad + 2 \int_{t}^{t+T_s} u^T(\tau)  ( \bar{R} \bar{K}_j -\bar{N}^T)\bar{x}(\tau) d\tau. 
\end{align*}
  Update $\tilde{\bar{P}}_{j+1}$ as
   $\tilde{\bar{P}}_{j+1} \leftarrow \bar{P}_j + \epsilon_j (\bar{H}_j+ \bar{Q} - \bar{K}_j^T \bar{R} \bar{K}_j)$\\
   \textbf{if} $ \quad \tilde{\bar{P}}_{j+1} \notin \mathcal{B}_q \quad$    \textbf{then}
        $\quad \bar{P}_{j+1} \leftarrow \bar{P}_0,$  $ \quad q \leftarrow q + 1$
      \textbf{elsif} $\quad  \|\tilde{\bar{P}}_{j+1} - \bar{P}_j\|/\epsilon_j < \varepsilon$\\
           $\quad$ \textbf{return} $P_j$ as an approximation to $P^*$\\
        \textbf{else} $\quad \bar{P}_{j+1} \leftarrow \tilde{\bar{P}}_{j+1}$\\
        \textbf{endif}\\
    $j \leftarrow j + 1$\\
\textbf{endloop}\\
for some tolerance $\varepsilon > 0$ and $j \geq 1$
\end{algorithm}

\begin{rem}
The set $\mathcal{B}_q$ in Algorithm~\ref{alg:model_free_VI_FDLQR} follows from Definition~\ref{defn:bounded_sequence}. As in Algorithm~\ref{alg:model_free_PI_FDLQR}, an exploration input is required during data collection, and the least-squares problem associated with \eqref{eq:model_free_VI_FDLQR} requires at least $\ell \geq \frac{n_x(n_x+1)}{2} + m n_x$ samples for solvability.
\end{rem}

\subsection{Model-Free Convergence and Robustness to Exploration Bias}

The convergence of Algorithms~\ref{alg:model_free_PI_FDLQR} and~\ref{alg:model_free_VI_FDLQR} is established next, followed by a result on the robustness of both algorithms to exploration-induced estimation bias.

\begin{thm}[FDLQR PI and VI Convergence]\label{thm:convergence}
Under Assumption~\ref{ass:stability_optimality} and persistent excitation, Algorithms~\ref{alg:model_free_PI_FDLQR} and~\ref{alg:model_free_VI_FDLQR} converge asymptotically to the optimal solutions $\bar{P}^*$ and $\bar{K}^*$. The control policy approaches the optimal augmented feedback law \eqref{eq:feedback_law} as $t \to \infty$.
\end{thm}

\begin{proof}
The convergence properties follow by analogy with the model-free PI and VI methods of \cite{Jiang2012} (Algorithm~\ref{alg:model_free_PI}) and \cite{Bian2016} (Algorithm~\ref{alg:model_free_VI}). By Theorem~\ref{thm_FDLQR}, the augmented-state representation guarantees existence of the optimal solution under the stated assumptions. The learning formulations \eqref{eq:model_free_PI_FDLQR} and \eqref{eq:model_free_VI_FDLQR} are augmented-state counterparts of \eqref{eq:model_free_PI} and \eqref{eq:model_free_VI}, and under persistent excitation, they inherit the same convergence guarantees.
\end{proof}

\begin{rem}
Compared with existing model-free RL formulations of LQR \cite{Bian2016, fazel2018global, Jiang2012, Rizvi2020, Vrabie2009, Yaghmaie2023LQRControl, Zaheer2023DifferenceFeedback, Zaheer2023DerivativeFeedback, Zhao2025Convergence_Sample_Complexity}, the proposed FDLQR algorithms shape the closed-loop frequency response in a formal and explicit manner. This flexibility comes at the cost of additional computational complexity, and the value iteration variant typically requires more iterations than the policy iteration variant, since policy iteration benefits from the narrower search space induced by an initial stabilizing gain.
\end{rem}

\begin{thm}[Robustness to Exploration-Induced Bias]\label{thm:bias}
Exploration-induced bias does not affect Algorithms~\ref{alg:model_free_PI_FDLQR} and~\ref{alg:model_free_VI_FDLQR}.
\end{thm}

\begin{proof}
Let the exploratory control input be $\hat{u}(t) = u(t) + \eta(t)$, where $u(t)$ is the nominal control and $\eta(t)$ is an additive exploration term. Let $\hat{P}_j$ and $\hat{K}_{j+1}$ denote the corresponding estimates of the cost and gain matrices. Substituting $\hat{u}$ into \eqref{eq:model_free_PI} gives
\begin{align*}
&x^T(t+ T_s)\hat{P}_j x(t + T_s) - x^T(t)\hat{P}_j x(t) \\
&= -\int_t^{t+T_s} x^T(\tau)(Q+ K_j^T R K_j) x(\tau) \, d\tau \\
&\quad + 2 \int_t^{t+T_s} (\hat{u}(\tau) + K_j x(\tau))^T R \hat{K}_{j+1} x(\tau) \, d\tau.
\end{align*}
Differentiating both sides yields
\begin{align*}
&2x^T(t+T_s)\hat{P}_j \dot{x}(t+T_s) - 2x^T(t)\hat{P}_j \dot{x}(t) \\
&= -x^T(t+T_s)(Q+ K_j^T R K_j)x(t+T_s) \\
&\quad + x^T(t)(Q + K_j^T R K_j)x(t) \\
&\quad + 2(\hat{u}(t+T_s) + K_j x(t+T_s))^T R \hat{K}_{j+1} x(t+T_s) \\
&\quad - 2(\hat{u}(t) +K_j x(t))^T R \hat{K}_{j+1} x(t).
\end{align*}
Expanding using $\dot{x}(t) = A x(t) + B u(t) + B \eta(t)$ produces additional terms in $\eta$. Applying \eqref{eq:policy_update}, the identity $2x^T \hat{P}_j B \eta = 2\eta^T R \hat{K}_{j+1} x$ holds, which causes all $\eta$-terms to cancel. The resulting equation, after integration, recovers the original ADP learning equation under the nominal policy $u$,
\begin{align*}
& x^T(t+T_s)\hat{P}_j x(t+T_s) - x^T(t)\hat{P}_j x(t) \\
&= -\int_t^{t+T_s} x^T(\tau)(Q + K_j^T R K_j)x(\tau) \, d\tau \\
&\quad + 2\int_t^{t+T_s} (u(\tau)+ K_j x(\tau))^T R \hat{K}_{j+1} x(\tau) \, d\tau,
\end{align*}
so that $\hat{P}_j = P_j$ and $\hat{K}_{j+1} = K_{j+1}$. The state-feedback algorithm is therefore unaffected by exploration bias.

For the augmented case, Theorem~\ref{thm_FDLQR} establishes the correspondence between the solutions $(\bar{P}_j, \bar{K}_{j+1})$ obtained from \eqref{eq:model_free_PI_FDLQR} and the solutions $(P_j, K_{j+1})$ obtained from \eqref{eq:model_free_PI}. The equivalent cancellation therefore applies to \eqref{eq:model_free_PI_FDLQR}. An analogous derivation, applied to \eqref{eq:model_free_VI} and \eqref{eq:model_free_VI_FDLQR}, establishes the result for the value iteration scheme. Hence Algorithms~\ref{alg:model_free_PI_FDLQR} and~\ref{alg:model_free_VI_FDLQR} are both robust to exploration-induced bias.
\end{proof}

\section{Numerical Simulation}\label{sec:simulation}

The proposed PI and VI algorithms are evaluated on two case studies: a double integrator and an active vibration isolation system.

\begin{example}[Double Integrator System]
Consider a double integrator plant with dynamics
\begin{align*}
\dot{x} &= \begin{bmatrix}
0 & 1 \\
0 & 0
\end{bmatrix}x + \begin{bmatrix}
0 \\
1
\end{bmatrix}u,
\end{align*}
where $x = \begin{bmatrix} x_1 & x_2 \end{bmatrix}^T$ contains the position $x_1$ and velocity $x_2$.
\end{example}

The control objective is to regulate the state to zero from a non-zero initial condition, penalizing low-frequency position errors to achieve zero steady-state error and high-frequency control effort to avoid actuator saturation and noise amplification. The frequency-dependent weights $Q(j\omega)$ and $R(j\omega)$ are realized as causal LTI filters. The state penalty is chosen as
\[
Q(j\omega) = \begin{bmatrix} \frac{1}{\omega^2} & 0 \\ 0 & 0 \end{bmatrix}, \qquad Q(j\omega) = Q_f^*(j\omega) Q_f(j\omega) \succeq 0,
\]
which suppresses position error at low frequencies, with DC gain tending to infinity as $\omega \to 0$. The factor is realized as $Q_f(j\omega) = \begin{bmatrix} \frac{1}{j\omega} & 0 \end{bmatrix}$, since
\[
Q_f^*(j\omega) Q_f(j\omega) = \begin{bmatrix} \frac{1}{-j\omega} \\ 0 \end{bmatrix}\begin{bmatrix} \frac{1}{j\omega} & 0 \end{bmatrix} = \begin{bmatrix} \frac{1}{\omega^2} & 0 \\ 0 & 0 \end{bmatrix} \succeq 0 \quad \forall \omega.
\]
The transfer function is thus $Q_f(s) = \begin{bmatrix} \frac{1}{s} & 0 \end{bmatrix}$.

\begin{figure}[!ht]
\centering
\includegraphics[width=0.8\linewidth]{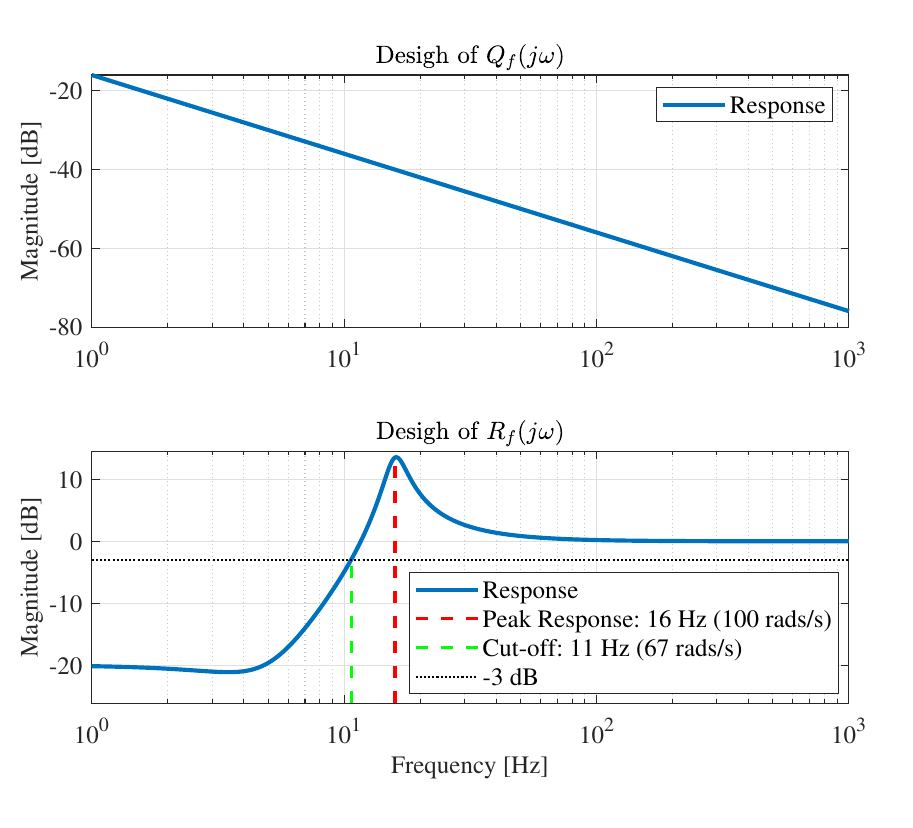}    
\caption{Frequency domain design of the state and control cost matrices ($Q_f(j\omega)$ and $R_f(j\omega)$).}
\label{fig:Q_R_omega_PI}
\end{figure}

The control penalty is chosen as $R(j\omega) = \rho \cdot \left| \frac{b_2 s^2 + b_1 s + b_0}{s^{2}+a_1 s+a_0} \right|^{2}$, factored as $R(j\omega) = R^{*}_{f}(j\omega) R_{f}(j\omega)$, with the second-order high-pass filter
\[
R_{f}(s) = \sqrt{\rho} \cdot \begin{bmatrix} \frac{b_2 s^2 + b_1 s + b_0}{s^{2}+a_1 s+a_0} \end{bmatrix}.
\]
The scaling parameter $\rho$ trades state regulation against control effort: small $\rho$ yields aggressive control with faster response, large $\rho$ yields smoother but slower response. The DC gain is $R_f(0) = \sqrt{\rho} \cdot \begin{bmatrix} b_0/a_0 \end{bmatrix}$ and the high-frequency gain is $R_f(s) \approx \sqrt{\rho} \cdot b_2$ as $s \to \infty$. The control filter parameters are thus chosen as  $b_2 = 1$, $b_1 = 30$, $b_0 = 10^3$, $a_1 = 20$, $a_0 = 10^4$, and $\rho = 1$ to meet the design goal. Fig.~\ref{fig:Q_R_omega_PI} shows the frequency responses of $Q_f(j\omega)$ (for channel $x_1)$ and $R_f(j\omega)$. The state penalty acts at low frequencies, while the control penalty rolls up at approximately $16.83$ dB/decade and peaks near $100$ rad/s.

\begin{figure}[!ht]
\centering
\includegraphics[width=0.7\linewidth]{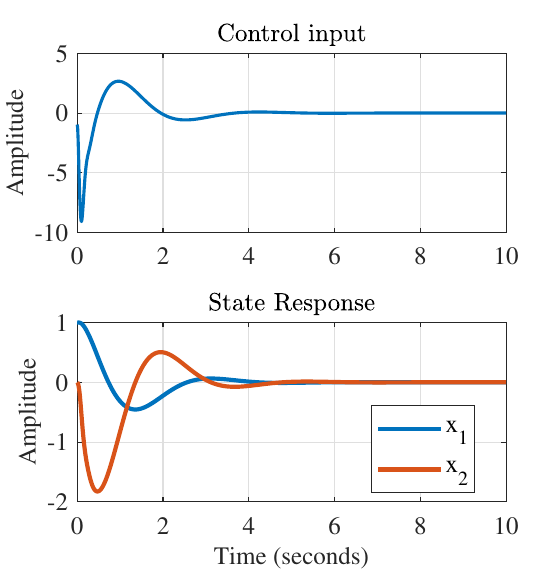}    
\caption{Control and state (position and velocity) response over time.}
\label{fig:state_traj_PI}
\end{figure}

Algorithm~\ref{alg:model_free_PI_FDLQR} is applied with initial condition $\bar{x}_0 = [1; 0; 0; 0; 0]$. The control and state trajectories are shown in Fig.~\ref{fig:state_traj_PI}, exhibiting stability and acceptable control. The optimal solution computed directly from the ARE \eqref{eq:aug_riccati} is
\begin{align*}
\overbrace{
\begin{bmatrix}
0.325 & 0.105 & 0.458 & 29.412 & 0.852 \\
0.105 & 0.049 & 0.113 & 13.674 & 0.409 \\
0.458 & 0.113 & 0.957 & 31.596 & 0.887 \\
29.412 & 13.674 & 31.596 & 3837.003 & 114.813 \\
0.852 & 0.409 & 0.887 & 114.813 & 3.443
\end{bmatrix}}^{\bar{P}^*_{ARE}}
\end{align*}

\begin{align*}
\overbrace{
\begin{bmatrix}
0.957 & 0.458 & 1.000 & -8871.513 & 13.852
\end{bmatrix}}^{\bar{K}^*_{ARE}}
\end{align*}
and the FDLQR PI solution is
\begin{align*}
\overbrace{
\begin{bmatrix}
0.329 & 0.106 & 0.461 & 29.648 & 0.860 \\
0.106 & 0.049 & 0.113 & 13.773 & 0.412 \\
0.461 & 0.113 & 0.965 & 31.622 & 0.887 \\
29.648 & 13.773 & 31.622 & 3863.418 & 115.660 \\
0.860 & 0.412 & 0.887 & 115.660 & 3.473
\end{bmatrix}}^{\bar{P}^*}
\end{align*}

\begin{align*}
\overbrace{
\begin{bmatrix}
0.965 & 0.462 & 1.000 & -8870.568 & 13.885
\end{bmatrix}}^{\bar{K}^*}
\end{align*}
The agreement between $(\bar{P}^*_{ARE}, \bar{K}^*_{ARE})$ and $(\bar{P}^*, \bar{K}^*)$ at the given precision confirms the accuracy of the proposed PI algorithm. The initial gain
\[
\bar{K}_0 = \begin{bmatrix} 2.309 & 0.7126 & 1.680 & -113.561 & 29.287 \end{bmatrix}
\]
was obtained by pole placement. The learning framework used $100$ intervals of $T_s = 0.01$ seconds, with multi-frequency sinusoidal exploration injected into the control input.

\begin{figure}[!ht]
\centering
\includegraphics[width=0.7\linewidth]{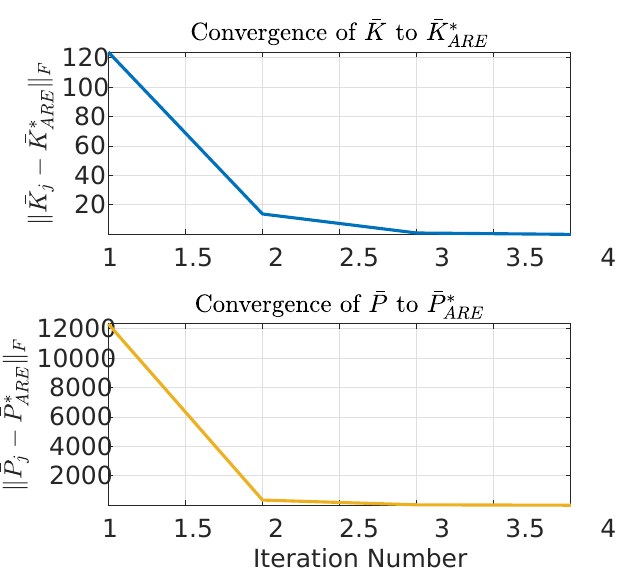}    
\caption{Convergence of proposed PI to optimal gain and ARE solution across iterations.}
\label{fig:convegence_traj_PI}
\end{figure}

\begin{figure}[!ht]
    \centering
    \subfloat[]{
        \includegraphics[width=0.45\textwidth]{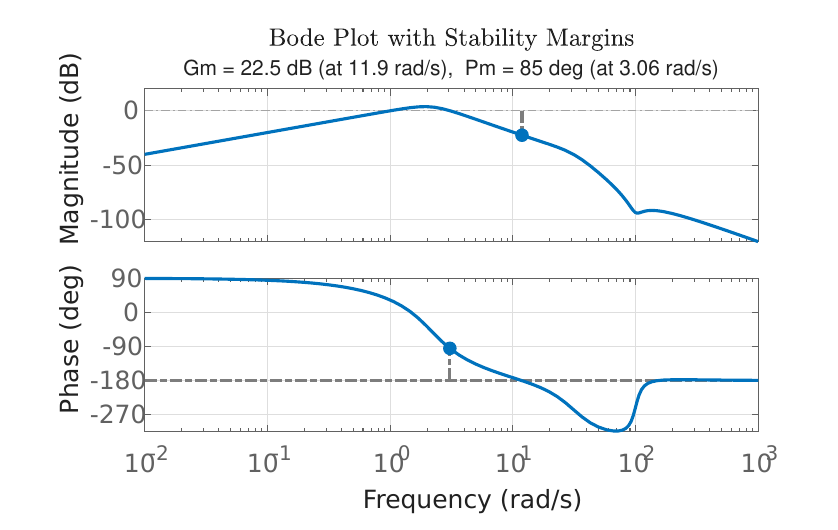}
        \label{fig:bode_FDLQR_PI}
    }
    \hfil
   \subfloat[]{
        \includegraphics[width=0.45\textwidth]{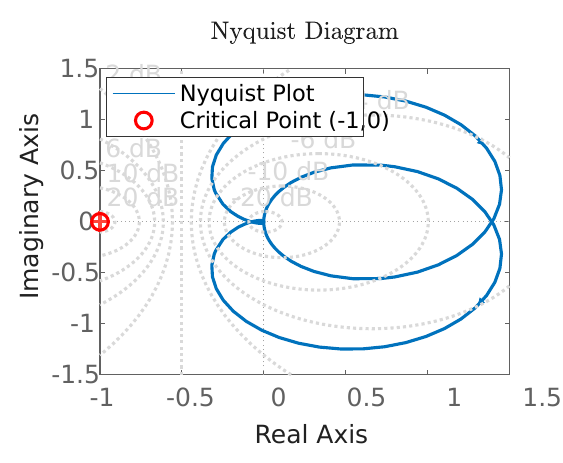}
        \label{fig:nyquist_FDLQR_PI}
    }
    \caption{Bode plot and Nyquist diagram of loop gain from Algorithm~\ref{alg:model_free_PI_FDLQR}.}
    \label{fig:compare_FDLQR_PI}
\end{figure}

\begin{figure}[!ht]
    \centering
    \subfloat[]{
        \includegraphics[width=0.45\textwidth]{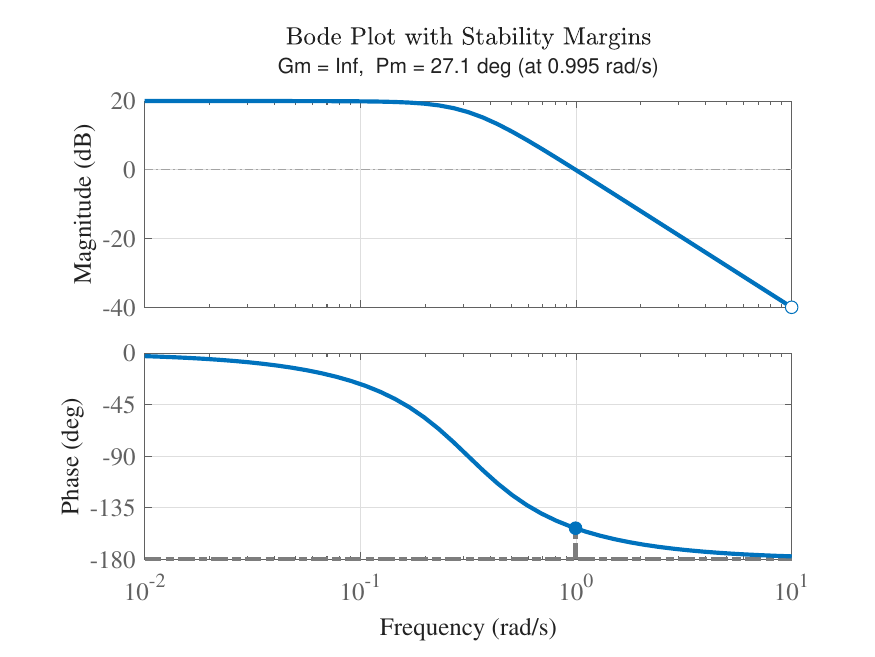}
        \label{fig:bode_LQR_PI}
    }
    \hfil
    \subfloat[]{
        \includegraphics[width=0.45\textwidth]{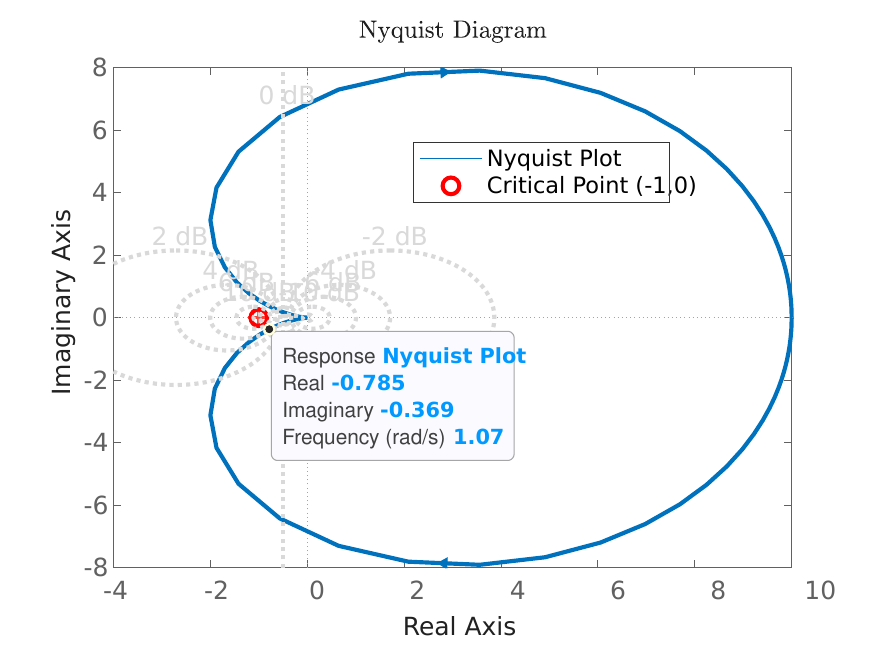}
        \label{fig:nyquist_LQR_PI}
    }
    \caption{Bode plot and Nyquist diagram of loop gain from Algorithm~\ref{alg:model_free_PI}.}
    \label{fig:compare_LQR_PI}
\end{figure}

The error norms $\|\bar{K}_j - \bar{K}^*_{ARE}\|$ and $\|\bar{P}_j - \bar{P}^*_{ARE}\|$ are shown in Fig.~\ref{fig:convegence_traj_PI}, with convergence achieved in $4$ iterations under the stopping criterion $\varepsilon = 10^{-2}$. For comparison, Algorithm~\ref{alg:model_free_PI} is also implemented with constant cost matrices $R = 0.1 I_1$ and $Q = I_2$, where $I_n$ denotes the identity matrix of dimension $n$. The Bode plots and Nyquist diagrams of the loop gain are shown in Figs.~\ref{fig:compare_FDLQR_PI} and~\ref{fig:compare_LQR_PI}. Algorithm~\ref{alg:model_free_PI_FDLQR} yields a Gain Margin (GM) of $22.5$ dB at $11.9$ rad/s and a Phase Margin (PM) of $85^\circ$ at $3.06$ rad/s (Fig.~\ref{fig:bode_FDLQR_PI}), while Algorithm~\ref{alg:model_free_PI} yields infinite GM and PM of $27.1^\circ$ at $0.995$ rad/s (Fig.~\ref{fig:bode_LQR_PI}). Although the constant-weight baseline appears stable across frequencies, Fig.~\ref{fig:nyquist_LQR_PI} reveals a hidden instability risk near $1.07$ rad/s, where the Nyquist plot approaches the critical point at approximately $0$ dB. The proposed PI algorithm addresses this risk across the frequency range, as shown in Fig.~\ref{fig:nyquist_FDLQR_PI}.

\begin{example}[Active Vibration Isolation]
Unwanted vibrations in precision Computer Numerically Controlled (CNC) manufacturing degrade machining accuracy, surface finish, and tool life. Active vibration isolation is therefore important for sensitive equipment such as high-speed spindles and optical measurement systems mounted on CNC machines. The FDLQR framework enables direct shaping of closed-loop behavior, penalizing state deviations and control effort selectively at critical frequencies, including the resonant modes of the machine structure and the harmonics of forced vibration from cutting forces. A single-axis active vibration isolation system, modeled as a second-order mass-spring-damper with an active actuator, has dynamics
\begin{align*}
\dot{x} &= \begin{bmatrix}
0 & 1 \\
-0.1 & -0.5
\end{bmatrix}x + \begin{bmatrix}
0 \\
1
\end{bmatrix}u.
\end{align*}
\end{example}

In CNC machines, floor vibrations occur at low frequencies, structural modes occur at mid-range resonant frequencies, and cutting forces and spindle harmonics occur at higher frequencies. The state penalty is chosen as
\[
Q(j\omega) = \begin{bmatrix} \frac{1225}{\omega^2} & 0 \\ 0 & 1\end{bmatrix},
\]
which emphasizes the low-frequency region for the position state while applying a constant penalty to the velocity state, since the system is fully observable. Without loss of generality, low frequencies are taken as $1$–$10$ Hz, mid-range as $50$–$100$ Hz, and higher frequencies as $> 200$ Hz. The factorization $Q(j\omega) = Q_f^*(j\omega) Q_f(j\omega) \succeq 0$ uses
\[
Q_f(j\omega) = \begin{bmatrix} \frac{35}{j\omega} & 0 \\ 0 & 1\end{bmatrix}.
\]
The $1/\omega^2$ term amplifies the position penalty up to around $\omega = 100$ rad/s ($\sim 16$ Hz), targeting CNC structural resonances, and reduces penalization at frequencies above $100$ Hz to allow the controller to focus on resonant peaks.

\begin{figure}[!ht]
\centering
\includegraphics[width=0.8\linewidth]{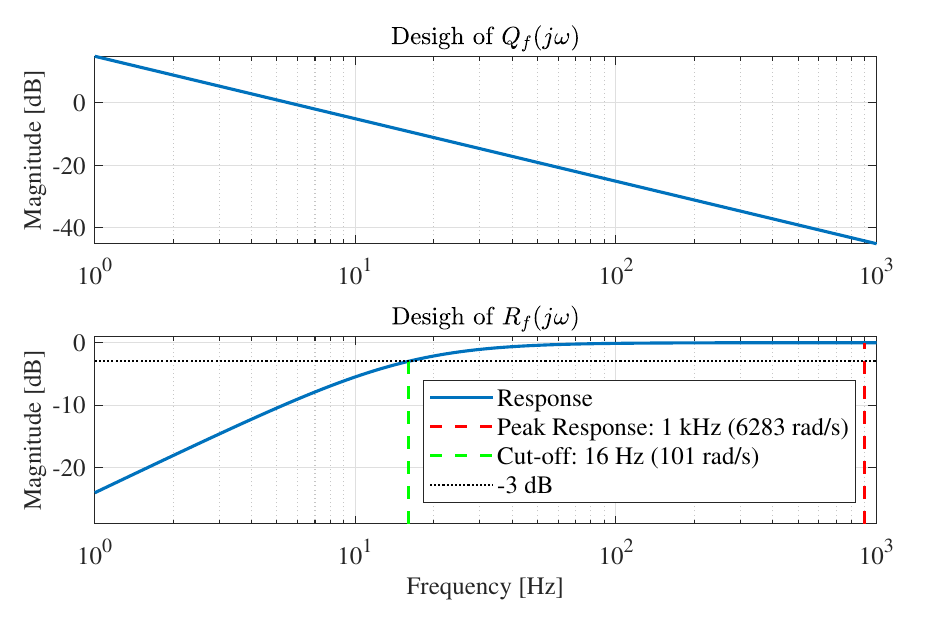}    
\caption{Frequency domain design of the state and control cost matrices ($Q_f(j\omega)$ and $R_f(j\omega)$).}
\label{fig:Q_R_omega_VI}
\end{figure}

The control penalty is chosen as $R(j\omega) = \frac{\omega^2}{\omega^2 + 10^4}$, a high-pass weighting that limits actuator effort at high frequencies and prevents amplifier saturation and noise amplification. This penalty rolls up at $16.83$ dB/decade beyond $100$ rad/s and admits the input filter $R_f(j\omega) = \frac{j\omega}{j\omega + 10^2}$. Fig.~\ref{fig:Q_R_omega_VI} shows the frequency responses of $Q_f(j\omega)$ (for channel $x_1$) and $R_f(j\omega)$. 

Algorithm~\ref{alg:model_free_VI_FDLQR} is applied to this configuration. The optimal control parameters from the ARE \eqref{eq:aug_riccati} are
\begin{align*}
\overbrace{
\begin{bmatrix}
4.633 & 0.767 & 2.652 & 0.704 \\
0.767 & 0.201 & 0.716 & 0.167 \\
2.652 & 0.716 & 3.587 & 0.457 \\
0.704 & 0.167 & 0.457 & 0.235
\end{bmatrix}}^{\bar{P}^*_{ARE}}
\end{align*}

\begin{align*}
\overbrace{
\begin{bmatrix}
6.395 & 1.541 & 4.375 & -10.454
\end{bmatrix}}^{\bar{K}^*_{ARE}},
\end{align*}
and the FDLQR VI solution is
\begin{align*}
\overbrace{
\begin{bmatrix}
4.634 & 0.768 & 2.652 & 0.704 \\
0.768 & 0.201 & 0.716 & 0.168 \\
2.652 & 0.716 & 3.586 & 0.458 \\
0.704 & 0.168 & 0.458 & 0.235
\end{bmatrix}}^{\bar{P}^*}
\end{align*}

\begin{align*}
\overbrace{
\begin{bmatrix}
6.397 & 1.541 & 4.376 & -10.454
\end{bmatrix}}^{\bar{K}^*}.
\end{align*}
\begin{figure}[!ht]
\centering
\includegraphics[width=0.7\linewidth]{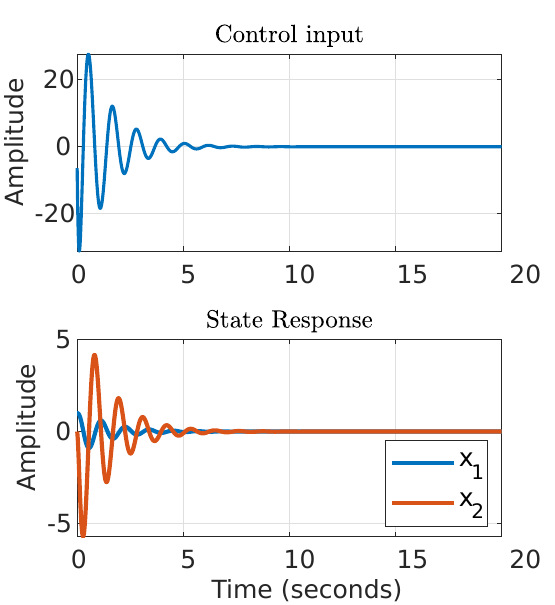}    
\caption{Control and state (position and velocity) response over time.}
\label{fig:state_traj_VI}
\end{figure}

The agreement between $(\bar{P}^*_{ARE}, \bar{K}^*_{ARE})$ and $(\bar{P}^*, \bar{K}^*)$ confirms the accuracy of the proposed VI algorithm. The controller parameters were initialized at zero. The training was divided into $5$ intervals of $T_s =5 \times 10^{-4}$ seconds, with step size $\epsilon_j = 1/(\sqrt{2j} + 10)$ for $j = 0, 1, 2, \ldots$, and the bounded set defined as $\mathcal{B}_q = \{ \bar{P} \in \mathbb{S}_{+}^n : |\bar{P}| \leq (q + 2) \times 10 \}$ for $q = 0, 1, 2, \ldots$. Sinusoidal exploration signals at multiple frequencies were added to the control input. The control and state trajectories under Algorithm~\ref{alg:model_free_VI_FDLQR} with initial condition $\bar{x}_0 = [1; 0; 0; 0]$ are shown in Fig.~\ref{fig:state_traj_VI}, exhibiting stable convergence to the equilibrium.

\begin{figure}[!ht]
\centering
\includegraphics[width=\linewidth]{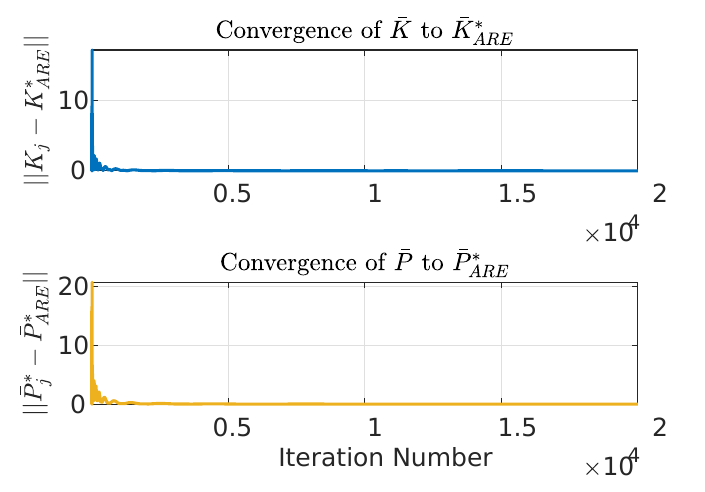}    
\caption{Convergence of proposed VI to optimal gain and ARE solution across iterations.}
\label{fig:convegence_traj_VI}
\end{figure}

\begin{figure}[!ht]
    \centering
    \subfloat[]{
        \includegraphics[width=0.45\textwidth]{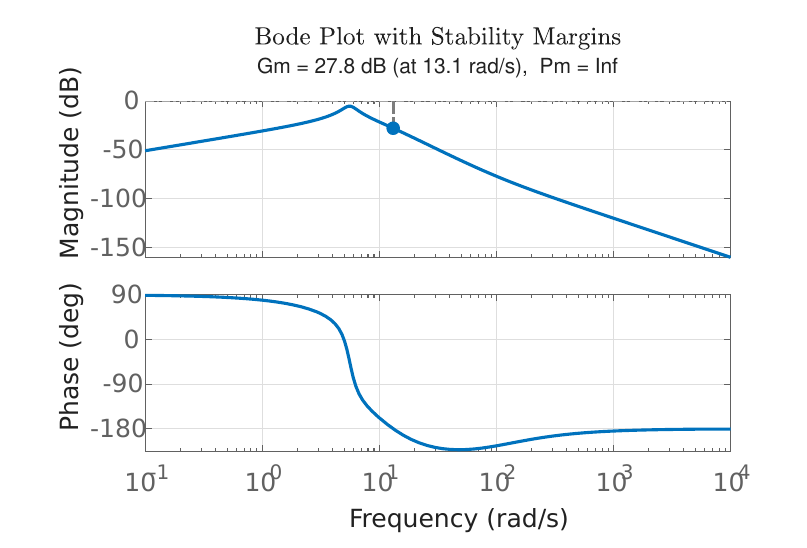}
        \label{fig:bode_FDLQR_VI}
    }
    \hfil
   \subfloat[]{
        \includegraphics[width=0.45\textwidth]{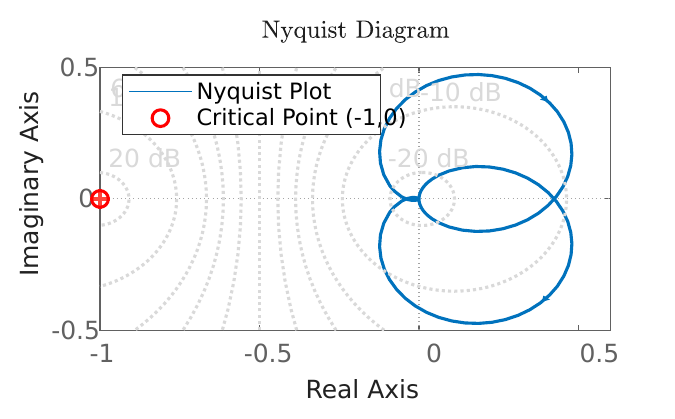}
        \label{fig:nyquist_FDLQR_VI}
    }
    \caption{Bode plot and Nyquist diagram of loop gain from Algorithm~\ref{alg:model_free_VI_FDLQR}.}
    \label{fig:compare_FDLQR_VI}
\end{figure}

\begin{figure}[!ht]
    \centering
    \subfloat[]{
        \includegraphics[width=0.45\textwidth]{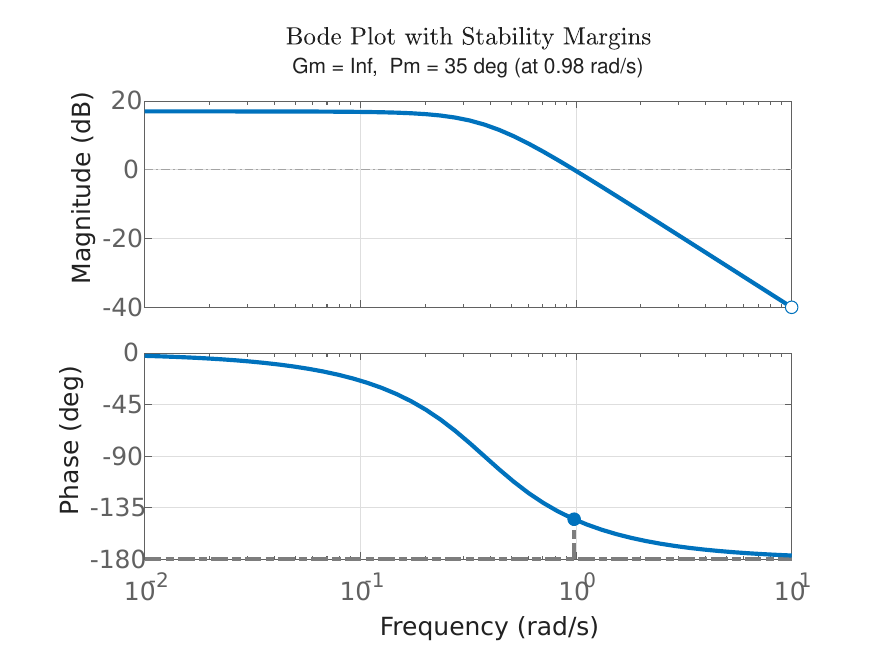}
        \label{fig:bode_LQR_VI}
    }
    \hfil
    \subfloat[]{
        \includegraphics[width=0.45\textwidth]{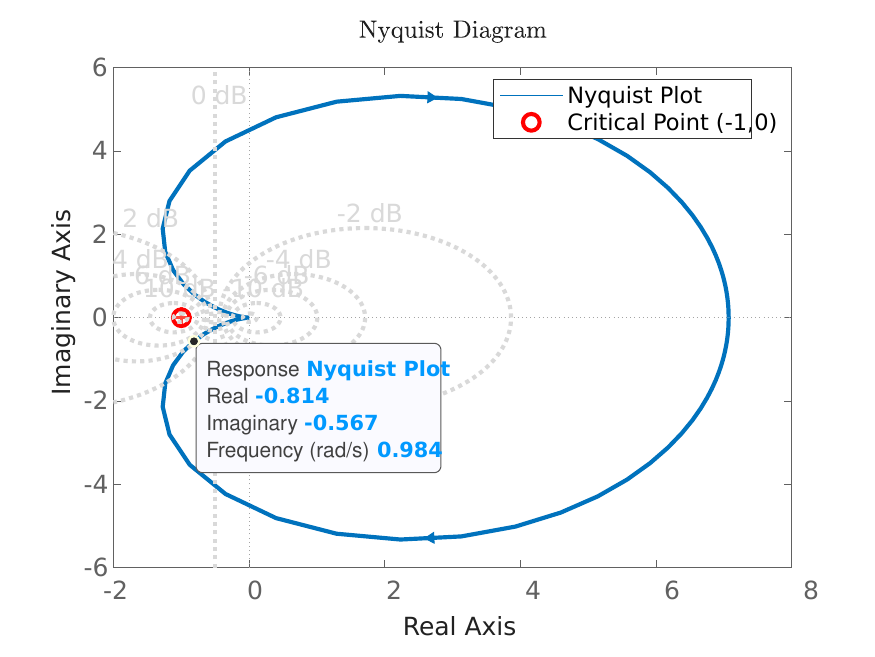}
        \label{fig:nyquist_LQR_VI}
    }
    \caption{Bode plot and Nyquist diagram of loop gain from Algorithm~\ref{alg:model_free_VI}.}
    \label{fig:compare_LQR_VI}
\end{figure}

The error norms $\|\bar{K}_j - \bar{K}^*_{ARE}\|$ and $\|\bar{P}_j - \bar{P}^*_{ARE}\|$ are shown in Fig.~\ref{fig:convegence_traj_VI}, with convergence achieved in $2 \cdot 10^4$ iterations under the stopping criterion $\varepsilon = 10^{-2}$. The higher iteration count, relative to the PI case in Example~1, reflects the absence of an initial stabilizing policy. For comparison, Algorithm~\ref{alg:model_free_VI} is also implemented with constant cost matrices $R = 0.2 I_1$ and $Q = I_2$. The Bode plots and Nyquist diagrams of the loop gain are shown in Figs.~\ref{fig:compare_FDLQR_VI} and~\ref{fig:compare_LQR_VI}. Algorithm~\ref{alg:model_free_VI_FDLQR} yields infinite PM and a GM of $27.8$ dB at $13.1$ rad/s (Fig.~\ref{fig:bode_FDLQR_VI}), while Algorithm~\ref{alg:model_free_VI} yields infinite GM and PM of $35^\circ$ at $0.98$ rad/s (Fig.~\ref{fig:bode_LQR_VI}). As in Example~1, the constant-weight baseline appears stable across frequencies, but Fig.~\ref{fig:nyquist_LQR_VI} reveals a hidden instability risk near $0.984$ rad/s where the Nyquist plot approaches the critical point at approximately $0$ dB. The proposed VI algorithm addresses this risk during the design, as shown in Fig.~\ref{fig:nyquist_FDLQR_VI}.

The two case studies illustrate complementary properties of the proposed algorithms. In both examples, the augmented FDLQR formulation captures hidden instability risks that the constant-weight model-free LQR baseline does not detect, demonstrating the value of frequency shaping for robust closed-loop design. In both cases, the exploration signals introduced during the learning phase did not produce measurable bias in the converged estimates and were removed after convergence, consistent with Theorem~\ref{thm:bias}.

A direct comparison between the FDLQR PI and VI variants highlights the trade-off between initialization requirements and convergence speed. The PI variant (Algorithm~\ref{alg:model_free_PI_FDLQR}) requires an initial stabilizing policy and converges in $4$ iterations in Example~1, while the VI variant (Algorithm~\ref{alg:model_free_VI_FDLQR}) does not require an initial stabilizing policy but converges in approximately $2 \cdot 10^4$ iterations in Example~2. Both variants involve a more complex design and learning equation than their constant-weight counterparts due to the additional design variables introduced by the frequency-dependent weighting filters.
\section{Conclusion}\label{sec:conclusions}

This paper developed a model-free reinforcement learning framework for frequency-domain linear quadratic regulator design. By augmenting the plant with frequency-dependent weighting filters and reformulating the spectral cost in the time domain, the frequency-shaped LQR problem reduces to a standard quadratic control problem on an augmented state, whose optimal control can be learned directly from data.
Two algorithms were derived: a policy iteration and value iteration. For both algorithms, convergence to the optimal solution of the associated algebraic Riccati equation was established under standard stabilizability and detectability conditions, along with robustness to exploration-induced bias.
The numerical case studies confirm that the proposed framework recovers the model-based optimal solution up to the chosen tolerance, while achieving frequency shaping of the closed-loop response that a constant-weight model-free LQR cannot capture. In addition, the framework exposes hidden instability risks that the constant-weight baseline fails to detect, highlighting the practical importance of frequency shaping in model-free settings.
Future work will extend the framework to disturbance and noise rejection in the \( \mathcal{H}_\infty \) setting, where known spectral characteristics of exogenous signals can be incorporated directly into the cost design.

\bibliography{ieeeconf}
\bibliographystyle{IEEEtranS}

\end{document}